\documentclass[conference]{IEEEtran}
\IEEEoverridecommandlockouts
\AtBeginDocument{%
  \providecommand\BibTeX{{%
    \normalfont B\kern-0.5em{\scshape i\kern-0.25em b}\kern-0.8em\TeX}}}

\usepackage{array}
\usepackage{tabularx}

\usepackage{adjustbox}
\usepackage{multirow}%
\usepackage{etoolbox}
\usepackage{enumitem}%
\usepackage{pifont}%
\usepackage{float}
\usepackage{subfig}
\usepackage{overpic}
\usepackage{booktabs}
\usepackage{amsmath}
\usepackage{amssymb}
\usepackage{hyperref}
\usepackage{balance}
\usepackage{cleveref}
\usepackage[ruled,lined,linesnumbered]{algorithm2e}
\usepackage{pifont}
\newcommand{\xmark}{\ding{55}}
\newcommand{\cmark}{\ding{51}}
\usepackage[table,xcdraw]{xcolor}
\usepackage{listings}
\crefname{lstlisting}{listing}{listings}
\Crefname{lstlisting}{Listing}{Listings}

\usepackage{tikz}
\usetikzlibrary{arrows.meta,positioning,fit,calc,shapes.geometric,backgrounds,decorations.pathreplacing}

\usepackage{amsmath,amsthm,mathtools}

\newtheorem{definition}{Definition}

\newcommand{\ourtool}{\textsc{TriGuard}\xspace}
\newcommand{\ie}{\textit{i.e.,}\xspace}
\newcommand{\eg}{\textit{e.g.,}\xspace}
\newcommand{\wrt}{\textit{w.r.t.}\xspace}

\usepackage{tcolorbox}
\newtcolorbox{findingbox}[1][]{
  colback=findingblue!3,
  colframe=findingblue!60,
  colbacktitle=findingblue!18,
  coltitle=black,
  fonttitle=\bfseries,
  title=#1,
  boxrule=0.5pt,
  left=2pt, right=2pt, top=1pt, bottom=1pt,
  before skip=2pt, after skip=3pt
}
\newcommand{\finding}[2]{\begin{findingbox}[Answer to RQ#1]#2\end{findingbox}}

\usepackage{colortbl}
\definecolor{graya}{HTML}{e6e6e6}

\usepackage{marvosym}
\usepackage{xcolor}
\definecolor{codegreen}{rgb}{0,0.6,0}
\definecolor{codegray}{rgb}{0.5,0.5,0.5}
\definecolor{codepurple}{rgb}{0.58,0,0.82}
\definecolor{shallowred}{rgb}{1,0.8,0.8}
\definecolor{impgreen}{HTML}{1B5E20}
\definecolor{impred}{HTML}{B71C1C}
\definecolor{rowperfect}{HTML}{E8F5E9}
\definecolor{hdrblue}{HTML}{E3F2FD}
\definecolor{rowalt}{gray}{0.93}
\definecolor{linkblue}{HTML}{1A3E7A}
\hypersetup{colorlinks=true,allcolors=linkblue}
\definecolor{findingblue}{HTML}{6A5ACD}
\newcommand{\tup}[1]{\textcolor{impgreen}{$\blacktriangle$\,{#1}}}
\newcommand{\tdown}[1]{\textcolor{impred}{$\blacktriangledown$\,{#1}}}
\newcommand{\tzero}{\textcolor{gray}{\textsf{--}}}

\lstdefinestyle{mystyle}{
    language=Java,
    commentstyle=\color{codegreen},
    keywordstyle=\color{blue},
    stringstyle=\color{codepurple},
    basicstyle=\fontfamily{zi4}\selectfont\scriptsize,
    breakatwhitespace=false,
    breaklines=true,                 
    captionpos=b,                    
    keepspaces=true,                 
    numbers=left,                    
    numbersep=5pt,                  
    showspaces=false,                
    showstringspaces=false,
    frame=none,
    xleftmargin=0.05\linewidth,
    xrightmargin=0pt,
    framexleftmargin=0.05mm,            
    framexrightmargin=0.05mm,           
    framextopmargin=0mm,             
    framexbottommargin=0mm,    
    showtabs=false,                  
    tabsize=2,
    aboveskip=3pt,
    belowskip=2pt,
    escapeinside={(*@}{@*)},
}
\usepackage{makecell}
\usepackage{threeparttable}
\makeatletter  
\newif\if@restonecol

\begin{document}
\title{Triangulating SAST False Positives and Rule Defects through Semantic Consistency Checking}

\author{
\IEEEauthorblockN{Kaixuan Li\textsuperscript{\Letter}}
\IEEEauthorblockA{\textit{Nanyang Technological University}\\
Singapore, Singapore\\
kaixuan.li@ntu.edu.sg}
\and
\IEEEauthorblockN{Yixiang Chen}
\IEEEauthorblockA{
\textit{East China Normal University}\\
Shanghai, China\\
yxchen@sei.ecnu.edu.cn}
}

\maketitle
\bstctlcite{IEEEexample:BSTcontrol}

\begin{abstract}
False positives are the dominant barrier to the adoption of Static Application Security Testing (SAST).
Most warning-confirmation methods judge the flagged code in isolation, which entangles two questions at different scopes: whether \emph{this} warning is false, and whether its \emph{rule} is well-designed. Disentangling them lets a method explain why a warning fires and surface the rule defects behind systematic false positives.

We recast SAST warning confirmation as structured semantic triangulation via the \textbf{Semantic Consistency Triangle}, which confirms a warning by diagnosing why it fired. The triangle decomposes confirmation into three independently checkable edges (Intent--Mechanism, Mechanism--Observation, Intent--Observation) at two scopes, where two edges judge the warning and one judges the rule. A single pass thus yields two complementary outputs: a per-warning decision that filters false positives, and a rule-level report $\mathcal{G}$ that pinpoints the design flaw behind systematic ones for upstream repair.
We instantiate it in \ourtool{}, an agentic prototype that extracts rule context and constructs code observations on demand, requiring no labeled data. 
On the OWASP Benchmark, \ourtool{} lifts CodeQL's precision from 72.71\% to 100\% at 98.80\% recall, raising F1 from 84.20\% to 99.40\%; on 11 C/C++ projects it reduces 1{,}211 Infer warnings to 92 and 259 Cppcheck warnings to 50, surfacing a previously-unknown heap out-of-bounds read; and across real-world projects it reports 13 vulnerabilities (9 acknowledged by maintainers, 7 fixed, including 3 CVEs) and 13 rule defects across four SAST tools (9 merged upstream).
\end{abstract}


\section{Introduction}\label{sec:intro}

Static Application Security Testing (SAST) tools are widely integrated into CI/CD pipelines, yet false positives remain their dominant practical limitation~\cite{fse-2023,fse24,lenarduzzi2023critical,lipp2022empirical}. 
Existing studies~\cite{heckman2011systematic,kang2022detecting,yedida2023actionable} report that 35--91\% of warnings are unactionable, and false positives are the primary driver of developer suppression~\cite{hu2025suppressed,smith2020johnny}.

To reduce the triage burden, automated warning confirmation methods have emerged along three lines: {learning-based}~\cite{liu2024finewave,kharkar2022learning,ge2024machine,yedida2023actionable}, {prompt-based}~\cite{lihaonan,wen2024automatically}, and {dynamic verification}~\cite{joshy2021validating,murali2024fuzzslice,bao2025alarms,rican2026}. {Yet each warning is the output of a detection rule that encodes a specific threat model and analysis assumptions, a rich semantic context available in tool documentation but largely unused by these methods.} They largely share an implicit assumption: the code context alone suffices to determine whether a warning is a true positive~\cite{guo2023mitigating}.
They feed the flagged code to an AI model and ask ``is this code vulnerable?'' Confirmation instead requires testing whether the code satisfies the conditions the rule is designed to detect.
Unlike a patch commit or a crash backtrace, where evidence is self-contained, a SAST warning is the endpoint of a complex reasoning chain inside the tool~\cite{bao2025alarms}. Judging it without understanding that chain forces the model to implicitly rediscover rule semantics from code alone, which generalizes poorly across rule types, tools, and languages.

\noindent{\textbf{A motivating false positive.}
Consider a regex-injection warning that CodeQL raises in Apache Dubbo (\S\ref{sec:motivating}, Listing~\ref{lst:io-example}). Attacker-controlled input does reach \texttt{String.matches()}, so the code is vulnerable in isolation, and any method that judges the code alone confirms the warning. But the flagged command is reachable only from localhost, where the rule's remote-attacker threat model never applies, making the warning a false positive. Only by consulting what the rule \emph{intends} to detect, and checking that intent against the program's actual deployment context, is the false alarm exposed.}

\begin{figure}[!t]
\centering
\scalebox{0.75}{
\begin{tikzpicture}[font=\small, thick]

\node[draw, rounded corners=3pt, align=center, minimum width=3cm, minimum height=1.2cm, fill=blue!5] (I) at (0,4) {\textbf{Intent (I)} \\ \footnotesize Rule's claimed risk};
\node[draw, rounded corners=3pt, align=center, minimum width=3cm, minimum height=1.2cm, fill=green!5] (M) at (-3.5,0) {\textbf{Mechanism (M)} \\ \footnotesize Detection logic};
\node[draw, rounded corners=3pt, align=center, minimum width=3cm, minimum height=1.2cm, fill=orange!5] (O) at (3.5,0) {\textbf{Observation (O)} \\ \footnotesize Code semantics at warning};

\draw[{Latex[length=2mm]}-{Latex[length=2mm]}, dashed, thick] (I) -- node[above left, align=right, font=\footnotesize]{I--M \textit{(rule-level)} \\ \textit{\color{red}Rule defect $\rightarrow \mathcal{G}$}} (M);
\draw[{Latex[length=2mm]}-{Latex[length=2mm]}, thick] (M) -- node[below, align=center, font=\footnotesize]{M--O \textit{(decides the warning)} \\ \textit{\color{red}Tool abstraction error}} (O);
\draw[{Latex[length=2mm]}-{Latex[length=2mm]}, thick] (I) -- node[above right, align=left, font=\footnotesize]{I--O \textit{(decides the warning)} \\ \textit{\color{red}Scenario mismatch}} (O);

\node[align=center, font=\itshape\small, color=black!70] at (0,1.5) {Decision: M--O\,$\wedge$\,I--O\\(I--M flags the rule)};

\end{tikzpicture}
}
\caption{The Semantic Consistency Triangle. Code-level edges (M--O, I--O) decide the warning; I--M flags a rule defect.}
\label{fig:semantic-triangle}
\end{figure}
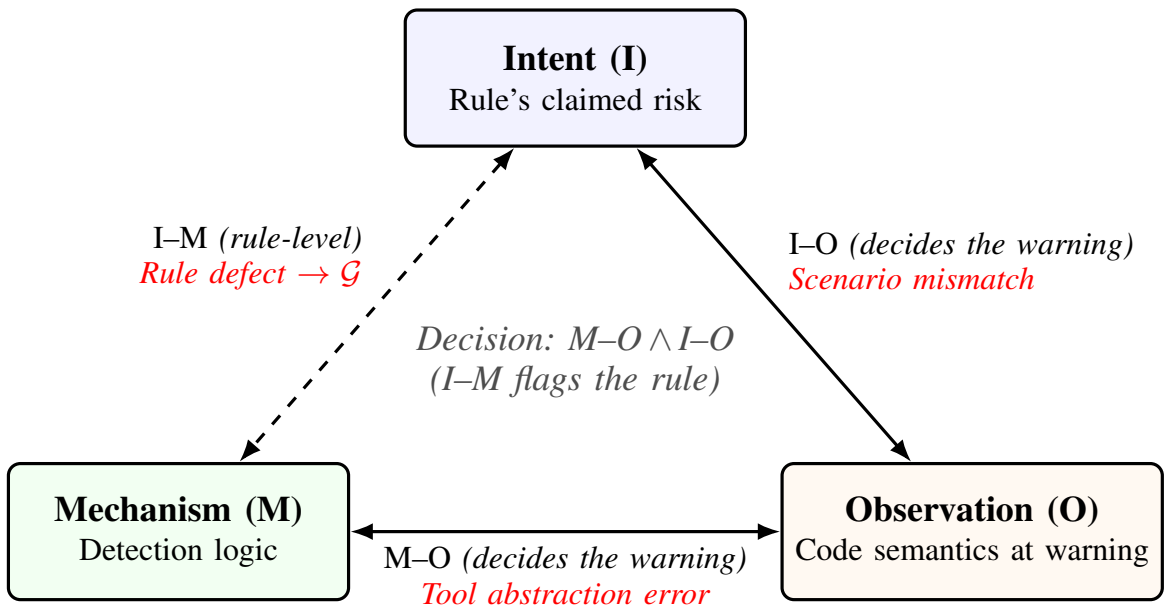

Code-only confirmation therefore conflates two questions at different scopes: whether \emph{this} warning is false, and whether the \emph{rule} that raised it is well-designed.
Two separable facets of the rule are thereby lost: \ding{182}~its \emph{design intent} (what vulnerability pattern it claims to detect) and \ding{183}~its \emph{implementation mechanism} (how the tool detects it, \eg{} taint propagation in CodeQL~\cite{codeql} or abstract-domain assertions in Infer~\cite{fbinfer}).

\noindent\textbf{Insight.}
In practice, experienced SAST users consult a rule's documentation before deciding whether a warning is actionable: it explains what vulnerability the rule targets and the assumptions under which the warning fires. They judge a warning by combining this rule-level intent and mechanism with the observed program behavior. A warning is genuine when the rule's mechanism is borne out by the observed code and the rule's intended threat still applies in the program's context, whereas whether the intent is faithfully implemented by the mechanism is a property of the rule itself. Warning confirmation is therefore a structured consistency check over three semantic dimensions at two scopes.

\noindent\textbf{Key Idea and Approach.}
To answer both questions at once, we propose the \textit{Semantic Consistency Triangle}. As shown in~\Cref{fig:semantic-triangle}, its three dimensions are \textbf{Intent}~(I), the vulnerability risk the rule claims to detect; \textbf{Mechanism}~(M), the actual detection logic the tool implements; and \textbf{Observation}~(O), the program semantics at the warning location.
Each inconsistency type localizes a different facet of the tool's over-approximation:
an I--M gap (rule over-approximation), an M--O gap (tool abstraction error), or an I--O gap (scenario mismatch). A single pass thus yields two outputs: \ding{182} a {per-warning decision} that labels a warning a true positive iff its two code-level edges (M--O and I--O) both hold, and \ding{183} a \textbf{rule-level defect report} $\mathcal{G}$, fed by the code-independent I--M check together with systematic M--O failures.
Because I--M is rule-level, an I--M gap flags the rule itself for repair (\S\ref{sec:problem-def}). Since systematic false positives share this rule-level root cause, flagging the rule once lets a single upstream fix remove the whole cluster for every user of the rule, instead of each user reviewing each warning.
We operationalize this framework in \ourtool{}, which uses an agentic workflow to bridge SAST rule semantics and code semantics. 
Given a warning, \ourtool{} scrapes SAST tool documentation and extracts a code observation at the warning location, then systematically checks all three consistency edges. 

We evaluate \ourtool{} on the OWASP Benchmark (2,740 Java test cases, 11 vulnerability types), where it raises CodeQL's precision from 72.71\% to 100\% at 98.80\% recall, lifting F1 from 84.20\% to 99.40\%. On 10 real-world Java projects, it reduces 646 CodeQL warnings to 381 for review at 89.8\% precision and 98.3\% recall; an independent audit confirms 342 of them as real defects.
It further generalizes to C/C++ with Infer and Cppcheck on 11 projects (\S\ref{sec:rq4}), and reports 13 real-world vulnerabilities (including 3 CVEs) and 13 rule defects across four SAST tools (9 merged upstream). 
Our contributions are:
\begin{itemize}
  \item \textbf{A two-scope consistency model.} We model warning confirmation as an explicit two-scope semantic consistency problem, with checks at the warning level and the rule level, making the rule's intent and mechanism explicit objects of analysis.

  \item \textbf{Framework and tool.} We propose the \emph{Semantic Consistency Triangle}, decomposing confirmation into three edges (I--M, M--O, I--O), each localizing a different facet of a sound tool's over-approximation, and operationalize it in \ourtool{}.

  \item \textbf{Cross-language, cross-tool evaluation.} We evaluate on two languages (Java, C/C++), three SAST tools (CodeQL, Infer, Cppcheck), and both benchmark and real-world settings, removing all of CodeQL's OWASP false positives and surfacing real vulnerabilities and merged rule defects (\S\ref{sec:rq5}); the rule-level output is independently validated against the rule-fix histories of four SAST tools.
  \item \textbf{Open science.} We release \ourtool{} with supplementary material at \url{https://github.com/MarkLee131/TriGuard} for reproducibility and future research.
\end{itemize}

\section{Background}\label{sec:background}

\subsection{Related Work}\label{sec:related}

\subsubsection{Landscape and Challenges of SAST False Positives}
Several empirical studies consistently report high false positive rates across SAST tools, languages, and vulnerability categories~\cite{fse-2023,fse24,lenarduzzi2023critical,kaur2020comparative,goseva2015capability,habib2018how,lipp2022empirical}, driving developer distrust and warning suppression~\cite{aloraini2019empirical,nachtigall2022large,oyetoyan2018myths,smith2020johnny}.
Guo et al.~\cite{guo2023mitigating} survey false-positive mitigation and identify recurring challenges, while Kang et al.~\cite{kang2022detecting} show that data leakage and duplication inflate reported effectiveness, leaving the ``Golden Features'' detector barely above a strawman after correction.
Complementary work traces the difficulty to a ``bumpy'' warning-classification landscape~\cite{yedida2023actionable}, the need for cross-version warning tracking to build reliable oracles~\cite{li2024tracking}, the dominance of false positives in developer suppression (50.8\% of which are useless)~\cite{hu2025suppressed}, and high false-negative rates that make retained-warning accuracy critical~\cite{thung2012extent}.
These findings collectively expose the limitation our work addresses: even approaches that ingest rule context bundle it into a single prompt and emit one per-warning decision, leaving warning-scope and rule-scope entangled.

\subsubsection{Automated Warning Confirmation}
Automated warning confirmation methods have emerged along three lines: 
\ding{182} {Learning-based approaches.} Feature-based classifiers~\cite{liu2024finewave,kharkar2022learning,yedida2023actionable} train models on labeled datasets using code, file, and warning-history features.
These methods require expensive annotation, generalize poorly across tools and languages~\cite{guo2023mitigating}, and may report overoptimistic results due to data leakage~\cite{kang2022detecting}.
\ourtool{} requires no labeled data: rule documentation alone provides the semantic grounding for cross-category generalization.
\ding{183} {Prompt-based approaches.}
LLift~\cite{lihaonan} combines LLM prompting with guided path analysis for Use-Before-Initialization bugs in the Linux kernel.
LLM4SA~\cite{wen2024automatically} feeds bug reports with code context to an LLM and uses domain-enriched questions to classify warnings. Such prompt-based methods bundle the rule context into a single prompt and emit only a per-warning decision.
\ourtool{} separates rule semantics into its two scopes (warning-level evidence via M--O/I--O, rule-level faithfulness via I--M): it represents intent and mechanism as distinct objects (Def.~\ref{def:rule-semantics}) and checks their consistency with the code observation along three edges (Def.~\ref{def:semantic-consistency}). Each edge maps to a distinct root cause, so a single pass reasons about \emph{why} a warning fired and yields both a per-warning decision and a rule-level defect report (\S\ref{sec:rq5}).
\ding{184} {Dynamic verification approaches.}
Helium~\cite{joshy2021validating} converts warning paths into compilable code fragments and tests them with fuzzers and symbolic executors.
FuzzSlice~\cite{murali2024fuzzslice} generates function-level slices and fuzzes them in isolation to prune false positives.
Lyso~\cite{bao2025alarms} uses directed greybox fuzzing to confirm true positives.
RICAN~\cite{rican2026} reliably eliminates \emph{input-agnostic} alarms by exercising their critical paths with dynamic testing and post-directed fuzzing.
These approaches give high-confidence results when a bug is triggered but require compilable, executable targets and do not reason about deployment context or rule-design flaws. \ourtool{} is complementary: it operates on source code and rule documentation alone, diagnoses false positives from rule over-approximation or scenario mismatch, and adapts to new languages without compilation.

\subsubsection{LLMs and Agents for Security Analysis}
Directly prompting LLMs to detect vulnerabilities yields unreliable results with high false positive rates~\cite{ullah2024llms}.
Recent benchmarks confirm that even tool-augmented LLM agents remain inconsistent on repository-level detection, both missing real bugs and over-flagging benign security guards~\cite{yildiz2025benchmarking}.
A recent comparative study of LLM agents for SAST false-positive filtering sharpens this picture: general-purpose agents reduce but do not eliminate false positives, with benefits that are backbone-dependent and traded against recall, and with residual errors concentrated in cryptography- and policy-related rules~\cite{xiong2026sifting}.
\ourtool{} instead uses the LLM as a semantic bridge between rule semantics and code semantics via structured consistency checks that isolate exactly these residual classes through dedicated edges (I--M for rule over-approximation, I--O for scenario mismatch), complementing existing SAST tools.
\ourtool{}'s agent realizes these checks through an Agent--Code Interface~\cite{yang2024sweagent}, autonomously invoking tools according to warning complexity and adaptively scaling its investigation depth with case difficulty (\S\ref{sec:tool-calling}).

\subsection{Motivating Example}\label{sec:motivating}

In \Cref{lst:io-example}, CodeQL's \texttt{java-regex-injection} rule\footnote{\url{https://codeql.github.com/codeql-query-help/java/java-regex-injection/}} flags code in Apache Dubbo's QoS module.
The rule warns that \texttt{args[0]}, originating from a client, is passed unsanitized to \texttt{String.matches()}, enabling a potential regular-expression denial-of-service (ReDoS) attack.
An approach that judges only the code would 
confirm this as a true positive, since the code \emph{is} technically vulnerable to regex injection.

\begin{figure}[!t]
\begin{lstlisting}[language=Java,caption={A motivating false positive from Apache Dubbo.}, label=lst:io-example]
// (*@\href{https://github.com/apache/dubbo/blob/3.3/dubbo-plugin/dubbo-qos/src/main/java/org/apache/dubbo/qos/command/impl/BaseOffline.java\#L49}{apache/dubbo/blob/3.3/dubbo-plugin/.../BaseOffline.java\#L49}@*)
public String execute(CommandContext ctx, String[] args) {
  String servicePattern = args[0]; // from QoS client
  for (MetadataInfo.ServiceInfo si : /* ... */) {
    if (si.getServiceKey()
.matches(servicePattern)) { (*@\hfill\colorbox{shallowred}{\scriptsize\textsf{$\leftarrow$ flagged}}@*)
      // take service offline
    }
  }
}
\end{lstlisting}
\end{figure}

However, applying the Semantic Consistency Triangle reveals that the warning is a false positive by examining the rule's own semantics against the code context.
The rule's \emph{intent} assumes an external, unauthenticated attacker who can inject crafted regex patterns via a network-facing input.
The code \emph{observation} reveals three layers of protection that invalidate this assumption: \ding{182}~Dubbo's QoS interface defaults to \texttt{acceptForeignIp=false} since version~2.6.4, restricting access to localhost; \ding{183}~the \texttt{offline} command requires \texttt{PRIVATE} permission level, accessible only to loopback callers; and \ding{184}~Dubbo's official security documentation explicitly excludes DoS mitigation from the framework's responsibility scope.
This is a \emph{beyond-the-code} finding. The code genuinely contains the vulnerable pattern, but the rule's assumed attacker model does not match the actual deployment context. Only by consulting \emph{what} the rule intends to detect can the false positive be diagnosed.

\subsection{Problem Definition}\label{sec:problem-def}

We now formalize the SAST warning confirmation task and ground it in the Semantic Consistency Triangle.

A \emph{SAST warning} is a pair $w = (p, r)$, where $p$ is a code location in the source code $\mathbb{C}$ of project~$\mathbb{P}$ and $r$ is the detection rule that flagged~$p$. A SAST tool $\mathit{T}$ applied to $\mathbb{P}$ produces a report $\mathcal{R} = \mathit{T}(\mathbb{P})$ with warnings $\mathcal{W} = \{w_1, \ldots, w_n\}$, and $\mathcal{D}$ denotes the tool's rule documentation, from which rule semantics are extracted.

\begin{definition}[Rule Semantics]\label{def:rule-semantics}
The \emph{rule semantics} of a detection rule $r$ is a pair $(I_r,\, M_r)$, where $I_r = (\nu_r, \alpha_r, \delta_r)$ is the \textbf{intent} and $M_r = (\mathit{src}_r, \mathit{snk}_r, \mathit{prop}_r, \mathit{san}_r)$ is the \textbf{mechanism}.
Both are \emph{rule-level} properties, fixed across all warnings from~$r$.
\end{definition}

Intuitively, the intent captures \emph{what} vulnerability the rule targets: $\nu_r$~is a vulnerability class (\eg{} CWE type and severity), $\alpha_r$~is an attacker profile describing who can trigger it and which inputs they control, and $\delta_r$~is a deployment posture specifying the conditions under which the weakness is exploitable.
The mechanism captures \emph{how} the rule detects it: $\mathit{src}_r$ and $\mathit{snk}_r$ are source and sink predicates over program expressions, $\mathit{prop}_r$~is a propagation relation modeling taint flow, and $\mathit{san}_r$~are sanitizer predicates recognizing neutralizing operations within the flow. This $(\mathit{src}_r,\mathit{snk}_r,\mathit{prop}_r,\mathit{san}_r)$ tuple is the data-flow instantiation of $M_r$.
This is the established source/sink/propagation/sanitizer taint model~\cite{schwartz2010taint,reps1995ifds}.
Pattern-based rules (Semgrep, SpotBugs) and abstract-interpretation rules (Infer) instantiate $M_r$ as a syntactic match or abstract-domain assertion; API-usage rules (weak hash, insecure randomness) as an insecure-API predicate. The triangle's M--O/I--M checks are agnostic to the form, requiring only that the mechanism be made explicit.
Documentation may also supply canonical examples $E_r$, which we use as optional demonstrations (\S\ref{sec:rule-semantics}) outside the rule semantics proper.

\begin{definition}[Code Observation]\label{def:observation}
The \emph{code observation} of a warning $w_i = (p_i, r_i)$ is a tuple $\mathcal{O}_i = (\mathcal{O}_i^{\mathsf{s}},\, \mathcal{O}_i^{\mathsf{c}},\, \mathcal{O}_i^{\mathsf{p}})$ that captures program facts at three levels of increasing scope.
$\mathcal{O}_i$ is a \emph{warning-level} property that varies per instance.
\end{definition}

Concretely, $\mathcal{O}_i^{\mathsf{s}}$~(statement-level) contains the flagged location with its local data and control dependencies;
$\mathcal{O}_i^{\mathsf{c}}$~(call-chain-level) contains the inter-procedural context along the data-flow path, including callers, callees, and value provenance;
$\mathcal{O}_i^{\mathsf{p}}$~(project-level) contains broader facts such as code liveness, trust boundaries, and deployment-specific security policies.
$\mathcal{O}_i$ is constructed incrementally by expanding from an initial intra-procedural slice.

During slicing we also record \emph{boundaries} (points where tracked flow exits the method), forming the set $\mathcal{B}$ that the agent resolves on demand in Phase~2 of Algorithm~\ref{alg:main} (\S\ref{sec:extraction}).

\begin{definition}[Semantic Consistency]\label{def:semantic-consistency}
A warning $w_i = (p_i, r_i)$ with observation $\mathcal{O}_i$ is evaluated along the triangle's three edges at \emph{two scopes}. At the \emph{warning scope}, $w_i$ is \emph{consistent} (and \ourtool{} returns a true positive) iff its two observation-anchored edges hold:
\[
\mathsf{MO}(M_{r_i}, \mathcal{O}_i) \;\wedge\; \mathsf{IO}(I_{r_i}, \mathcal{O}_i).
\]

$\mathsf{MO}$ requires the mechanism's predicted flow to be realized in $\mathcal{O}_i$, and $\mathsf{IO}$ that this flow entail the intent's threat ($M_{r_i}, \mathcal{O}_i \models I_{r_i}$); their failures are the M--O and I--O inconsistencies. At the \emph{rule scope}, the third edge $\mathsf{IM}(I_{r_i}, M_{r_i})$ is a code-independent property of $r_i$ alone: its violation flags the rule as defective (feeding $\mathcal{G}$, \S\ref{sec:problem-def}) without deciding whether the warning is kept, which depends only on $\mathsf{MO}\wedge\mathsf{IO}$.
\end{definition}

Geometrically, the two edges incident to the observation $\mathcal{O}_i$ (M--O, I--O) decide whether a warning is retained, while the remaining edge (I--M) never touches the code and is therefore rule-level. The I--M check thus does not filter warnings. An over-broad rule still raises genuine true positives (\eg{} a coarse weak-crypto rule that correctly flags a real \texttt{MD5} use), so filtering every warning of an I--M-defective rule would introduce false negatives. Instead, each warning is decided by $\mathsf{MO}\wedge\mathsf{IO}$: spurious warnings from an over-broad rule are filtered because they also violate a code-level edge, while $\neg\mathsf{IM}$ reports the rule defect for upstream repair.

$\mathsf{IM}(I_r, M_r)$ holds when $M_r$ operationalizes $I_r$: the patterns it matches are necessary conditions of~$\nu_r$, and $(\mathit{src}_r, \mathit{snk}_r)$ align with~$\alpha_r$; its failure is a rule over-approximation affecting \emph{all} warnings from~$r$.
$\mathsf{MO}(M_r, \mathcal{O}_i)$ holds when the assumptions of $M_r$ are satisfied in $\mathcal{O}_i$: the predicted data-flow paths are reachable in $\mathcal{O}_i^{\mathsf{c}}$ and no unrecognized sanitizer in $\mathcal{O}_i^{\mathsf{s}}$ neutralizes the threat; its failure is an instance-specific tool abstraction error in a sound-but-incomplete analysis~\cite{livshits2015soundiness}.
$\mathsf{IO}(I_r, \mathcal{O}_i)$ holds when the risk described by $I_r$ is realizable in $\mathcal{O}_i^{\mathsf{p}}$: $\alpha_r$ matches the actual access model and $\delta_r$ applies; its failure reasons are beyond the code and indicate a scenario mismatch.

Every false positive is a symptom of over-approximation: by Rice's theorem the exact property is undecidable~\cite{rice1953classes}, so a sound tool needs a conservative surrogate with an unavoidable false-positive region~\cite{livshits2015soundiness}. We decompose this over-approximation by \emph{locus} (which edge is violated) and \emph{fixability} (whether improving the rule removes it): rule-fixable causes (I--M and systematic M--O) form the defect set $\mathcal{G}$, while inherent ones (I--O scenario mismatch and instance-specific M--O) are resolved per warning.

\noindent\textbf{Task Formulation.}
Given $(\mathbb{C}, \mathcal{R}, \mathcal{D})$ with report $\mathcal{R} = \mathit{T}(\mathbb{P})$, \ourtool{} produces two complementary outputs.
\ding{182}~\emph{Warning decisions:} a classifier $\mathcal{F}\colon \mathcal{W} \to \{\textit{TP}, \textit{FP}\}$ that, for each $w_i = (p_i, r_i)$, extracts $(I_{r_i}, M_{r_i})$ from~$\mathcal{D}$, constructs~$\mathcal{O}_i$ from~$\mathbb{C}$, and sets $\mathcal{F}(w_i) = \textit{TP}$ iff its two observation-anchored edges hold, $\mathsf{MO}(M_{r_i}, \mathcal{O}_i) \wedge \mathsf{IO}(I_{r_i}, \mathcal{O}_i)$ (Def.~\ref{def:semantic-consistency}), and \textit{FP} otherwise.
\ding{183}~\emph{A rule-defect set} that flags detection rules whose semantics are themselves flawed, independent of any single warning:
\[
\begin{aligned}
\mathcal{G} = {}&\{\, r : \neg\,\mathsf{IM}(I_r, M_r) \,\} \\
&\cup\; \{\, r : \mathsf{MO}(M_r, \cdot) \text{ systematically fails across } \mathcal{W}_r \,\},
\end{aligned}
\]
where $\mathcal{W}_r \subseteq \mathcal{W}$ are the warnings raised by~$r$. The first term is an \emph{I--M defect} (\eg{}~\Cref{lst:im-example}), the second a systematic \emph{M--O defect}; flagging $r \in \mathcal{G}$ thus yields an actionable, rule-level defect report for maintainers (\S\ref{sec:rq5}).
The objective is to maximize the precision of $\mathcal{F}$ at minimal recall cost while surfacing rule defects in $\mathcal{G}$, using only $(\mathbb{C}, \mathcal{R}, \mathcal{D})$ as inputs.

\subsection{Illustrating the Consistency Checks}\label{sec:triangle-examples}

We illustrate the I--M and M--O checks with two more false positives from the same CodeQL scan of Apache Dubbo; the I--O check was illustrated by the motivating example (\S\ref{sec:motivating}).

\noindent\textbf{I--M Inconsistency (Rule Over-Approximation):}
\Cref{lst:im-example} shows code flagged by CodeQL's weak-cryptography rule~\cite{codeql-weak-crypto}.
The intent targets weak or broken algorithms (\eg{} MD4, DES, RC4)~\cite{nist-sp800-131a,nist-sp800-57}, but the mechanism matches algorithm-name strings against a list that includes ``EC'', which here denotes strong secp256r1 ECDSA with SHA-256 signing.
The I--M edge breaks because this name matching is too coarse for the intent, conflating strong elliptic-curve cryptography with genuinely weak algorithms.
This is a code-independent defect that every project using standard EC key generation inherits.

\begin{figure}[h]
\begin{lstlisting}[language=Java,caption={I--M inconsistency: CodeQL flags ECDSA (strong) as ``potentially weak.''}, label=lst:im-example]
// (*@\href{https://github.com/apache/dubbo/blob/3.3/dubbo-plugin/dubbo-security/src/main/java/org/apache/dubbo/security/cert/DubboCertManager.java\#L319}{DubboCertManager.java\#L319}@*)
KeyPairGenerator g =
    KeyPairGenerator.getInstance("EC"); (*@\hfill\colorbox{shallowred}{\scriptsize\textsf{$\leftarrow$ flagged}}@*)
g.initialize(
    new ECGenParameterSpec("secp256r1"),
    new SecureRandom());
// ...
ContentSigner signer = new JcaContentSignerBuilder(
    "SHA256withECDSA").build(privateKey);
\end{lstlisting}
\end{figure}

\noindent\textbf{M--O Inconsistency (Tool Abstraction Error):}
\Cref{lst:mo-example} shows code flagged by CodeQL's tainted-arithmetic rule, which treats the public parameter \texttt{len} as a taint source and warns that \texttt{len\,*\,2} may overflow. 
The observation shows otherwise: every production caller passes a bounded value, either \texttt{bs.length} via the single-parameter overload or \texttt{Math.min(\allowbreak{}4,\,attempt)}.
The M--O edge breaks because the mechanism's intra-procedural taint model is too shallow to see that no call chain delivers attacker-controlled values; the signature \emph{could} accept dangerous values, but the concrete call sites do not, making this an \emph{instance-specific} finding.

\begin{figure}[h]
\begin{lstlisting}[language=Java,caption={M--O inconsistency: mechanism marks \texttt{len} as user-controlled but all callers pass bounded values.}, label=lst:mo-example]
// (*@\href{https://github.com/apache/dubbo/blob/3.3/dubbo-common/src/main/java/org/apache/dubbo/common/io/Bytes.java\#L397}{Bytes.java\#L397}@*)
public static String bytes2hex(
    byte[] bs, int off, int len) {
  if (off + len > bs.length) throw new IOOBE();
  char[] cs = new char[len * 2]; (*@\hfill\colorbox{shallowred}{\scriptsize\textsf{$\leftarrow$ flagged}}@*)
  for (int i = 0; i < len; i++) { /* ... */ }
  return new String(cs);
}

// All six production call sites:
Bytes.bytes2hex(preface);      // overload: (bs,0,bs.length)
Bytes.bytes2hex(getMD5(s),0,Math.min(4,attempt));
\end{lstlisting}
\end{figure}

\section{Approach}\label{sec:methodology}

\subsection{Overview}

\begin{figure*}[]
    \centering
    \includegraphics[width=\linewidth]{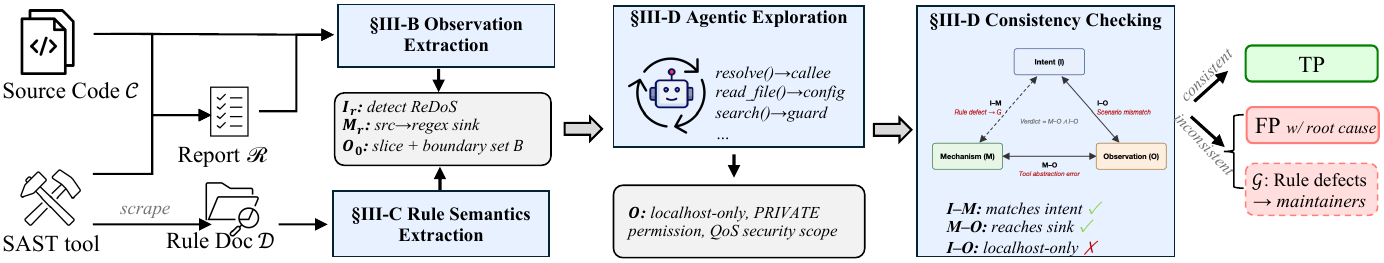}
    \caption{Overview of \ourtool{}.
    }
    \label{fig:overview}
\end{figure*}

\Cref{fig:overview} illustrates the end-to-end workflow of \ourtool{}.
Given a SAST report and the project source code, the workflow proceeds in three phases: \ding{182}~extracting the rule context $\langle I_r, M_r, E_r \rangle$ from the rule documentation and building an initial code observation $\mathcal{O}_0$ via program slicing; \ding{183}~expanding $\mathcal{O}_0$ into a richer observation $\mathcal{O}$ through agent-driven resolution of cross-function boundaries; and \ding{184}~performing Triangle Consistency Checking over $\langle I_r, M_r, E_r, \mathcal{O} \rangle$ via LLM reasoning to produce two complementary outputs: a per-warning decision (retaining true positives, filtering false positives) and a rule-level defect report $\mathcal{G}$ that flags design flaws for upstream maintainers.
Algorithm~\ref{alg:main} formalizes this process.

\subsection{Boundary-Aware Observation Extraction}\label{sec:extraction}
For each warning at location $p_i$, we extract an initial code observation $\mathcal{O}_0$ using lightweight AST-based program slicing. Rather than constructing a full program dependence graph, we parse the source into an abstract syntax tree and perform intra-procedural backward slicing by tracking variable definitions from the sink location upward within the enclosing method. For each statement that defines a tracked variable, we extract its right-hand-side variables and continue tracking recursively. 
A key feature of this approach is boundary detection. When a tracked variable originates from a method call, field access, or collection operation, the algorithm marks it as a \textit{boundary}, \ie{} a point where data flow crosses the method scope. Safe methods (\eg{} \texttt{toString}, \texttt{length}) are excluded via a whitelist. Each boundary carries a resolution hint (\eg{} ``find implementation'') that guides the agent's on-demand cross-function investigation (Phase~2, L8-L18 in Algorithm~\ref{alg:main}). This design keeps the slicer lightweight while explicitly delegating inter-procedural analysis to the LLM agent.

The slice also identifies \textit{security patterns} near the sink (\eg{} prepared statements, sanitizer calls). The resulting $\mathcal{O}_0$ is the minimal observation; the agent expands it on demand by resolving boundaries (Phase~2), accumulating cross-function evidence into $\mathcal{O}$.

\subsection{Structured Rule Semantics Extraction}\label{sec:rule-semantics}
For each rule $r_i$ we extract the Intent $I_{r_i}$ and Mechanism $M_{r_i}$ of Definition~\ref{def:rule-semantics} from the tool's documentation $\mathcal{D}$ (\eg{} for a SQL-injection rule, the intent that untrusted input must not reach query construction, and the mechanism's source/sink/sanitizer patterns). When the documentation provides canonical examples $E_r$, we use them as optional in-context demonstrations. Separating Intent from Mechanism is what enables the I--M check (\Cref{lst:im-example}).

\begin{algorithm}[t]
\caption{Semantic Consistency Triangle Checking of \ourtool{}}
\label{alg:main}
\scriptsize
\DontPrintSemicolon
\KwIn{SAST report $\mathcal{R} = \{w_i = (p_i, r_i)\}_{i=1}^{n}$, source code $\mathbb{C}$, rule documentation $\mathcal{D}$}
\KwOut{Confirmed report $\mathcal{R}' \subseteq \mathcal{R}$; rule-defect set $\mathcal{G}$ (\S\ref{sec:problem-def})}
\BlankLine
$T \gets \textsc{ParseAST}(\mathbb{C})$\;
$\mathcal{R}' \gets \emptyset$\;
$\mathcal{G} \gets \emptyset$\;
\ForEach{$w_i = (p_i, r_i) \in \mathcal{R}$}{
\tcp{Extract rule context and initial observation}
    $\langle I_{r_i}, M_{r_i}, E_{r_i} \rangle \gets \textsc{ExtractRuleContext}(r_i, \mathcal{D})$\;
    \lIf{$\neg\,\mathsf{IM}(I_{r_i}, M_{r_i})$}{$\mathcal{G} \gets \mathcal{G} \cup \{r_i\}$}\tcp*{rule-level I--M check}
    $(\mathcal{O}_0, \mathcal{B}) \gets \textsc{ExtractObservation}(T, p_i)$ 
    $\mathcal{O} \gets \mathcal{O}_0$\;
    \BlankLine
    \tcp{Agent-driven observation expansion}
    \While{$\mathcal{B} \neq \emptyset$ \textbf{and} budget not exhausted}{
        $b \gets \textsc{SelectBoundary}(\mathcal{B}, M_{r_i})$ \tcp*{Prioritize by rule relevance}
        $f \gets \textsc{ResolveTarget}(b, \mathbb{C})$\;
        \eIf{$f \neq \bot$}{
            $(\mathcal{O}_f, \mathcal{B}_f) \gets \textsc{ExtractObservation}(T, f)$\;
            $\mathcal{O} \gets \mathcal{O} \cup \mathcal{O}_f$\;
            $\mathcal{B} \gets (\mathcal{B} \setminus \{b\}) \cup \mathcal{B}_f$\;
        }{
            $\mathcal{B} \gets \mathcal{B} \setminus \{b\}$\;
        }
    }
    \BlankLine
    \tcp{Triangle check (decision and root cause)}
    $(v_i, c_i) \gets \textsc{TriangleCheck}(I_{r_i}, M_{r_i}, E_{r_i}, \mathcal{O})$\;
    \eIf{$v_i = \mathit{TP}$}{
        $\mathcal{R}' \gets \mathcal{R}' \cup \{w_i\}$\;
    }{
        \If{$c_i = \neg\mathsf{MO}$}{
            $\textsc{RecordMO}(r_i, c_i)$\tcp*{log M--O failure reason}
        }
    }
}
\tcp{Post-pass: systematic M--O rule defects (\S\ref{sec:problem-def})}
\ForEach{rule $r$ s.t.\ $\mathsf{MO}$ fails for the same reason across $\mathcal{W}_r$}{
    $\mathcal{G} \gets \mathcal{G} \cup \{r\}$\;
}
\Return{$\mathcal{R}',\ \mathcal{G}$}
\end{algorithm}

\subsection{Agentic Triangle Consistency Checking}\label{sec:triangle-checking}

Triangle Consistency Checking integrates a \textit{ReAct} loop~\cite{yao2023react}, motivated by the need for adaptive investigation depth: simple cases are settled from $\mathcal{O}_0$, while hard cases trigger multi-step cross-function analysis, avoiding a whole-program analysis upfront. 
At each step the agent, given the rule context $\langle I_r, M_r, E_r \rangle$, the accumulated observation $\mathcal{O}$, and its trajectory so far, forms a \textit{thought} about what evidence is still missing, takes an \textit{action} (a tool call), and folds the returned \textit{observation} into its working memory; the loop ends when it issues a \texttt{conclude} action or exhausts a budget of $k$ tool calls. The tools (\Cref{tab:agent-tools}) form a structured \textit{Agent--Code Interface} (ACI)~\cite{yang2024sweagent} through which the LLM interacts with the project.

\begin{table}[]
\caption{Agent tools within \ourtool{}.}
\label{tab:agent-tools}
\centering
\resizebox{\linewidth}{!}{
\begin{tabular}{@{}lc>{\raggedright\arraybackslash}p{6cm}@{}}
\toprule
\textbf{Category} & \textbf{Tool} & \textbf{Description} \\
\midrule

\multirow{4}{*}{Code Understanding}
  & \texttt{extract\_observation} & Slice a target function \\ \cline{2-3}

  & \texttt{read\_file} & Read source file contents\\ \cline{2-3}

  & \texttt{search\_codebase} & Search for code across the project \\ \cline{2-3}

  & \texttt{analyze\_dataflow} & Trace dataflow paths between variables \\
\midrule
\multirow{2}{*}{Boundary Resolution}
  & \texttt{resolve\_target} & Locate the definition of a boundary target \\ \cline{2-3}
  & \texttt{get\_call\_graph} & Retrieve callers or callees of a method \\
\midrule

\multirow{2}{*}{Security Knowledge}
  & \texttt{get\_security\_patterns} & Query known sanitizer and guard patterns \\ \cline{2-3}

  & \texttt{get\_safe\_api\_list} & Check API against safe/dangerous list \\
\midrule
\multirow{3}{*}{FP Detection}
  & \texttt{analyze\_return\_value} & Analyze method return value semantics \\ \cline{2-3}
  & \texttt{evaluate\_condition} & Evaluate branch condition satisfiability \\ \cline{2-3}
  & \texttt{check\_path\_reachability} & Verify if a flagged path is reachable \\
\midrule

Rule Understanding
  & \texttt{inspect\_rule} & Browse detection rule context\\
\midrule
Project Configuration
  & \texttt{get\_project\_config} & Retrieve build and security configurations \\
\bottomrule
\end{tabular}
}
\end{table}

The prompt decomposes each check into explicit sub-questions (\eg{} for M--O, whether the flagged path is reachable and whether a guard the tool missed is present) rather than asking for a single yes/no answer; canonical examples from $E_r$, when available, calibrate the LLM.

The agent terminates as soon as the decision is settled: if a warning-level edge (M--O or I--O) clearly fails, the agent concludes a false positive (tagged with the broken edge and the assumption that failed) without resolving the other edge; if both warning-level edges hold, it concludes a true positive. If instead the $k$-call budget is exhausted, any unchecked warning-level edge defaults to consistent, a conservative choice that retains the warning rather than risk a missed vulnerability.

\section{Implementation}

We implement \ourtool{} in Python. The AST-based program slicer uses tree-sitter~\cite{tree-sitter} for multi-language parsing. 
The agent is built on LangGraph~\cite{langgraph}. Each warning is processed as an independent agent invocation with its own tool-call budget.
\ourtool{} operates as a drop-in post-processor: it consumes a SAST report in the tool's native format and produces a filtered report in the same format, removing only the warnings classified as false positives. 
No modifications to the SAST tool are required. 
For convenience, a bundled scraper can auto-collect $\mathcal{D}$ from a tool's published documentation, so onboarding a new tool needs no manual collection.

\section{Evaluation}\label{sec:eval}

\subsection{Research Questions}

We evaluate \ourtool{} through five research questions:

\begin{description}[leftmargin=1em]
    \item[RQ1 (Effectiveness):] How effective is \ourtool{} at improving SAST report precision on the OWASP Benchmark \wrt the state of the art, and what is the computational cost?
    \item[RQ2 (Robustness):] How robust is \ourtool{} across diverse vulnerability types?
    \item[RQ3 (Ablation Study):] What is the contribution of each component within \ourtool{}?
    \item[RQ4 (Generalizability):] Can \ourtool{} generalize across a different programming language, SAST tool, analysis paradigm, and vulnerability domain?
    \item[RQ5 (Practicality):] Does \ourtool{} deliver actionable value to security auditors on real-world production code? 
\end{description}

\subsection{Experimental Setup}\label{sec:setup}

\noindent\textbf{Datasets.}
We evaluate on four datasets spanning two languages.
\ding{182} \textit{OWASP Benchmark}~\cite{owasp-benchmark} (RQ1--RQ3) is an actively maintained Java test suite containing 2,740 test cases across 11 vulnerability types with ground-truth labels. 
\ding{183} \textit{OSS C/C++ Projects} (RQ4) comprises 11 open-source C/C++ projects analyzed with Infer and Cppcheck (\Cref{tab:rq4-cpp}).
\ding{184} \textit{Real-world Projects} (RQ5) comprises {10} popular Java open-source projects, used to evaluate practicality on production code.
\ding{185} \textit{Rule-Fix Histories} (RQ3) of four SAST tools (CodeQL, Cppcheck, Semgrep, and Infer) are independent oracles for the rule-level (I--M) output: 10 rules whose maintainers \emph{later} fixed an intent--mechanism design defect (5 in CodeQL, 3 in Cppcheck, and 2 in Semgrep), reconstructed before each fix, plus 31 security rules without such a fix as negative controls (9 each in CodeQL, Cppcheck, and Semgrep, and 4 in Infer).

\noindent\textbf{SAST Tools.}
We evaluate \ourtool{} on three widely adopted SAST tools:
\textit{CodeQL}~\cite{codeql} (RQ1--RQ3, RQ5) is a semantic code analysis engine maintained by GitHub, known for its expressive query language and deep dataflow analysis. We run CodeQL 2.23.7 with the \texttt{java-security-extended} suite. 
\textit{Infer} v1.2.0 (RQ4) is an abstract-interpretation analyzer~\cite{fbinfer}, run with its default interprocedural analyses.
\textit{Cppcheck}~\cite{cppcheck} v2.20.1 (RQ4) is a C/C++ static analyzer, run with its error and warning checkers.

\noindent\textbf{Real-World Projects and Ground Truth.}
We randomly sample actively maintained projects (commits in the last three months) from the Java projects with GitHub security advisories and the C/C++ projects in OSS-Fuzz, keeping those that build and produce SAST warnings: 10 Java and 10 C/C++ projects, plus the widely used \texttt{redis} (77.5k GitHub stars).
Two authors independently labeled their warnings without seeing \ourtool{}'s results (Cohen's $\kappa$ of 0.92 and 0.937).

\noindent\textbf{Baselines.} We compare against six baselines: \ding{182}~{LLM4SA} \cite{wen2024automatically}, single-prompt classification with majority voting; \ding{183}~{RuleCtx}, our prior approach~\cite{aila2024} given the same LLM, tools, and rule documentation as \ourtool{} but without the triangle's edge decomposition; \ding{184}~{LLift}~\cite{lihaonan}, LLM prompting with guided path analysis; \ding{185}~{Heuristic-Only}, pattern-matching rules without an LLM; and the recent \ding{186}~{BugLens}~\cite{li2025buglens} and \ding{187}~{LLM4PFA}~\cite{du2025llm4pfa} (re-implemented, as its full tool was not released at the time of our experiments).

\noindent\textbf{Environment.} 
{We use OpenAI's \texttt{gpt-5-mini} (snapshot \texttt{gpt-5-mini-2025-08-07}). All LLM-based baselines are evaluated on this same model and settings.} 
All runs use a $k{=}50$ tool-call budget.
To account for variability in LLM output, we average each measurement across three runs.

\noindent\textbf{Metrics.} 
Besides reporting Precision, Recall, and F1, we report \emph{Precision Lift}~$\Delta P = (P_{\text{after}} {-} P_{\text{before}}) / P_{\text{before}}$ and \emph{Recall Cost}~$\Delta R = (R_{\text{before}} {-} R_{\text{after}}) / R_{\text{before}}$ to quantify the trade-off introduced by \ourtool{}, measuring relative precision gain and recall sacrifice respectively. On the real-world Java and C/C++ projects, which have no benchmark labels, we follow prior work on warning filtering~\cite{wen2024automatically,li2025buglens,du2025llm4pfa}: we label each analyzer's own warnings under the same criteria and compute precision and recall over them, so defects that an analyzer never reports are outside the scope of a filter.

\subsection{RQ1: Effectiveness Analysis}\label{sec:rq1}

\begin{table*}[]
\caption{Effectiveness and cost on the OWASP Benchmark. \textcolor{impgreen}{$\blacktriangle$}\,/\,\textcolor{impred}{$\blacktriangledown$}~indicate change (in percentage points) relative to the CodeQL (baseline). Cost and time apply to the LLM-based methods.}
\label{tab:result}
\centering
\resizebox{0.88\linewidth}{!}{%
\begin{tabular}{@{}l ccc lll rrr@{}}
\toprule
& \multicolumn{6}{c}{\textbf{Effectiveness}} & \multicolumn{3}{c}{\textbf{Cost \& Efficiency}} \\
\cmidrule(lr){2-7}\cmidrule(lr){8-10}
Method & TP & FP & FN & Precision & Recall & F1 & Total Cost & Cost/Warn & Time/Warn \\
\midrule
CodeQL (baseline) & 1,415 & 531 & 0 & 72.71\% & 100.00\% & 84.20\% & -- & -- & -- \\
\midrule
\rowcolor{rowalt}
LLM4SA~\cite{wen2024automatically}  & 1,398 & 417 & 17 & 77.02\% (\tup{+4.31}) & 98.80\% (\tdown{$-$1.20}) & 86.56\% (\tup{+2.36}) & \$19.50 & \$0.010 & 1.7s \\
RuleCtx  & 1,108 & 9 & 307 & 99.19\% (\tup{+26.48}) & 78.30\% (\tdown{$-$21.70}) & 87.52\% (\tup{+3.32}) & \$17.35 & \$0.009 & 21.7s \\
\rowcolor{rowalt}
LLift~\cite{lihaonan}  & 1,373 & 291 & 42 & 82.51\% (\tup{+9.80}) & 97.03\% (\tdown{$-$2.97}) & 89.18\% (\tup{+4.98}) & \$25.71 & \$0.013 & 13.3s \\
Heuristic-Only     & 1,240 & 390 & 175 & 76.07\% (\tup{+3.36}) & 87.63\% (\tdown{$-$12.37}) & 81.44\% (\tdown{$-$2.76}) & \$0 & -- & -- \\
\rowcolor{rowalt}
BugLens~\cite{li2025buglens} & 1,300 & 31 & 115 & 97.67\% (\tup{+24.96}) & 91.87\% (\tdown{$-$8.13}) & 94.68\% (\tup{+10.48}) & \$76.32 & \$0.039 & 184.9s \\
LLM4PFA~\cite{du2025llm4pfa} & 1,413 & 531 & 2 & 72.69\% (\tdown{$-$0.02}) & \textbf{99.86}\% (\tdown{$-$0.14}) & 84.13\% (\tdown{$-$0.07}) & \$11.02 & \$0.006 & 29.3s \\
\ourtool{} & 1,398 & 0 & 17 & \textbf{100.00}\% (\tup{+27.29}) & 98.80\% (\tdown{$-$1.20}) & \textbf{99.40}\% (\tup{+15.20}) & \$30.80 & \$0.016 & 75.5s \\
\midrule
Manual Triage & -- & -- & -- & -- & -- & -- & -- & -- & 5--15 min~\cite{codecureagent} \\
\bottomrule
\end{tabular}
}
\vspace{1mm}
\end{table*}

\Cref{tab:result} presents the overall results.
CodeQL initially produces {1,946} warnings on the OWASP Benchmark, of which 1,415 are true positives, and 531 are false positives. While CodeQL achieves perfect recall, its precision of 72.71\% means that more than one in four warnings is spurious, yielding an F1 score of 84.20\%. 
After applying \ourtool{}, precision rises to {100\%} while recall remains at {98.80\%}, with only 17 true positives misclassified. This yields a Precision Lift $\Delta P = 37.53\%$ at a Recall Cost $\Delta R = 1.20\%$, and the F1 score improves to \textbf{99.40\%} (\tup{15.20} percentage points). 
LLM4SA makes a single decision over the same rule context, reaching 77.02\% precision and 86.56\% F1, 12.84 percentage points below \ourtool{} in F1.
RuleCtx reaches the highest baseline precision (99.19\%) but only by filtering 307 real vulnerabilities, which lowers recall to 78.30\% (F1 87.52\%, 11.88 points below \ourtool{}).
LLift, which we port to Java, asks whether the tainted data is sanitized before it reaches the sink. It filters 240 of the 531 false positives but also 42 real vulnerabilities, reaching 82.51\% precision and 89.18\% F1, 10.22 points below \ourtool{}.
Heuristic-Only reaches only 76.07\% precision and 81.44\% F1, indicating that fixed pattern rules do not capture the diversity of false positive causes.
\ourtool{} removes all 531 CodeQL false positives while reducing warning volume by 28.2\%, cutting the triage burden prior studies identify as the main obstacle to SAST adoption~\cite{nachtigall2022large,oyetoyan2018myths}.

As \Cref{tab:result} shows, LLM4PFA keeps all 531 false positives, as it only checks whether the sink is reachable, and here only safe values reach it.
BugLens, a multi-stage LLM approach on the same model, misses 115 vulnerabilities.

\noindent\textbf{Cost Analysis.}
\ourtool{} costs \$30.80 in total, or \$0.016 and 75.5\,s per warning (\Cref{tab:result}). This is 60\% cheaper and 2.4$\times$ faster per warning than BugLens, the next most accurate method. Tool calling makes it costlier than the single-prompt LLM4SA (\$19.50 in total) and the tool-free LLift (\$25.71), but early termination (\S\ref{sec:triangle-checking}; 38.0\% fewer tokens on clear M--O inconsistencies) keeps cost low.

\finding{1}{On the OWASP Benchmark, \ourtool{} removes all 531 CodeQL false positives, reaching 100\% precision, 98.80\% recall, and an F1 of 99.40\%, 4.72 percentage points above the strongest baseline, BugLens. It costs \$0.016 and 75.5\,s per warning, less than half of BugLens's cost and time.}

\subsection{RQ2: Robustness Across Vulnerability Types}

\begin{table*}[]
\caption{Per-category effectiveness. \textcolor{impgreen}{$\blacktriangle$}/\textcolor{impred}{$\blacktriangledown$}: change in points; \colorbox{rowperfect}{\strut highlighted rows} reach a 100\% F1.}
\label{tab:per-category}
\centering
\resizebox{0.88\linewidth}{!}{%
\begin{tabular}{@{}llr rrr lll@{}}
\toprule
\textbf{Category} & \textbf{CWE} & \textbf{\# Test Cases}
  & \multicolumn{3}{c}{\textbf{CodeQL (baseline)}}
  & \multicolumn{3}{c}{\textbf{+ \ourtool{}}} \\
\cmidrule(lr){4-6}\cmidrule(lr){7-9}
 & & & Precision & Recall & F1 & Precision & Recall & F1 \\
\midrule
\rowcolor{rowperfect}
SQL Injection       & CWE-89  & 504 & 56.78\% & 100.00\% & 72.44\% & 100.00\% (\tup{+43.22}) & 100.00\% (\tzero) & 100.00\% (\tup{+27.56}) \\
XSS                 & CWE-79  & 455 & 73.21\% & 100.00\% & 84.54\% & 100.00\% (\tup{+26.79}) & 99.59\% (\tdown{$-$0.41}) & 99.80\% (\tup{+15.26}) \\
\rowcolor{rowperfect}
Command Injection   & CWE-78  & 251 & 66.32\% & 100.00\% & 79.75\% & 100.00\% (\tup{+33.68}) & 100.00\% (\tzero) & 100.00\% (\tup{+20.25}) \\
Path Traversal      & CWE-22  & 268 & 66.83\% & 100.00\% & 80.12\% & 100.00\% (\tup{+33.17}) & 90.98\% (\tdown{$-$9.02}) & 95.28\% (\tup{+15.16}) \\
\rowcolor{rowperfect}
LDAP Injection      & CWE-90  & 59  & 67.50\% & 100.00\% & 80.60\% & 100.00\% (\tup{+32.50}) & 100.00\% (\tzero) & 100.00\% (\tup{+19.40}) \\
\rowcolor{rowperfect}
Weak Hashing        & CWE-328 & 236 & 79.63\% & 100.00\% & 88.66\% & 100.00\% (\tup{+20.37}) & 100.00\% (\tzero) & 100.00\% (\tup{+11.34}) \\
Weak Randomness     & CWE-330 & 493 & 100.00\% & 100.00\% & 100.00\% & 100.00\% (\tzero) & 99.54\% (\tdown{$-$0.46}) & 99.77\% (\tdown{$-$0.23}) \\
Trust Boundary      & CWE-501 & 126 & 77.57\% & 100.00\% & 87.37\% & 100.00\% (\tup{+22.43}) & 96.39\% (\tdown{$-$3.61}) & 98.16\% (\tup{+10.79}) \\
\rowcolor{rowperfect}
XPath Injection     & CWE-643 & 35  & 68.18\% & 100.00\% & 81.08\% & 100.00\% (\tup{+31.82}) & 100.00\% (\tzero) & 100.00\% (\tup{+18.92}) \\
\rowcolor{rowperfect}
Cookie Security     & CWE-614 & 67  & 100.00\% & 100.00\% & 100.00\% & 100.00\% (\tzero) & 100.00\% (\tzero) & 100.00\% (\tzero) \\
\rowcolor{rowperfect}
Crypto              & CWE-327 & 246 & 82.80\% & 100.00\% & 90.59\% & 100.00\% (\tup{+17.20}) & 100.00\% (\tzero) & 100.00\% (\tup{+9.41}) \\
\midrule
\textbf{Total}      &         & 2,740 & 72.71\% & 100.00\% & 84.20\% & \textbf{100.00}\% (\tup{+27.29}) & 98.80\% (\tdown{$-$1.20}) & \textbf{99.40}\% (\tup{+15.20}) \\
\bottomrule
\end{tabular}}
\end{table*}

\Cref{tab:per-category} reports per-category effectiveness across the 11 vulnerability types.
After applying \ourtool{} on CodeQL, no category retains a residual false positive, and F1 exceeds 99\% in 9 of the 11 categories (7 reach 100\%). The largest precision gain is +43.22 pp on SQL Injection.
The five injection-type categories (SQL Injection, Command Injection, LDAP Injection, XPath Injection, and XSS) share a common false-positive cause: CodeQL's taint propagation over-approximates data flow through sanitizers and framework-provided validators, which the M--O check catches by testing whether the mechanism's taint assumptions hold against the actual code.
Trust Boundary (CWE-501) improves from 87.37\% to 98.16\% F1 (\tup{+10.79} pp) because the triangle separates output encoding (relevant to XSS) from input validation (relevant to trust-boundary violations), a distinction CodeQL's rule conflates.

\ourtool{} misses 17 real vulnerabilities in four categories: Path Traversal (12), Trust Boundary (3), XSS (1), and Weak Randomness (1); we analyze them in \S\ref{sec:error-analysis}.

\finding{2}{\ourtool{} is robust across all 11 vulnerability types: no category retains a residual false positive, and F1 exceeds 99\% in 9 of 11.}

\subsection{RQ3: Ablation Study}\label{sec:ablation}

\begin{figure}[]
\centering
\includegraphics[width=0.75\linewidth]{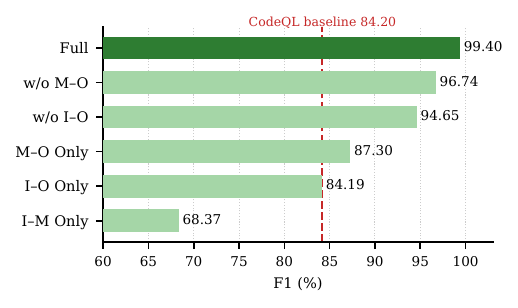}
\caption{Per-edge ablation on the OWASP Benchmark: \ourtool{} (Full) and variants that drop (keep only) one edge.}
\label{fig:ablation}
\end{figure}

Because M--O and I--O decide whether a warning is kept, \Cref{fig:ablation} shows their contributions directly: removing I--O keeps 141 more false positives and lowers F1 by 4.75 percentage points, and removing M--O keeps 75 more and lowers F1 by 2.66 percentage points. Both edges are therefore needed, and no single edge suffices: the strongest single-edge variant (M--O Only) still trails Full by over 12 percentage points, and I--O or I--M alone falls to or below the baseline. 

\noindent\textbf{Root-Cause Attribution.}
On a random sample of 100 correctly identified false positives, every failure-type label is correct. On the real-world Java projects, the I--O check filters 57 false positives on which M--O found no mechanism failure, and an M--O-only view finds only 7 of the 8 CodeQL rule defects, missing the one from the I--M check (\S\ref{sec:rq5}).

\begin{table}[t]
\caption{I--M validation against each tool's rule-fix history.}
\label{tab:im-validation}
\centering
{\scriptsize
\setlength{\tabcolsep}{3pt}
\begin{tabularx}{\linewidth}{@{}l>{\raggedright\arraybackslash}Xc@{}}
\toprule
Rule & I--M defect & Found \\
\midrule
\multicolumn{3}{@{}l}{\textit{CodeQL (Java)}} \\
\rowcolor{rowalt}
\href{https://github.com/github/codeql/pull/17869}{\texttt{weak-crypto-algorithm}} & hashes treated as encryption & \cmark \\
\href{https://github.com/github/codeql/pull/18084}{\texttt{potentially-weak-crypto-algorithm}} & incomplete hash allowlist & \cmark \\
\rowcolor{rowalt}
\href{https://github.com/github/codeql/pull/16482}{\texttt{weak-crypto-algorithm}} & \texttt{ECB} matched in \texttt{RSA/ECB} & \cmark \\
\href{https://github.com/github/codeql/pull/16772}{\texttt{tainted-permissions-check}} & local sources, remote intent & \cmark \\
\rowcolor{rowalt}
\href{https://github.com/github/codeql/pull/17075}{\texttt{stack-trace-exposure}} & mixes in \texttt{getMessage()} & \cmark \\
\midrule
\multicolumn{3}{@{}l}{\textit{Cppcheck (C/C++)}} \\
\rowcolor{rowalt}
\href{https://github.com/cppcheck-opensource/cppcheck/commit/6bc0df2}{\texttt{shiftTooManyBits}} & mixes in sign-bit shifts & \cmark \\
\href{https://github.com/cppcheck-opensource/cppcheck/commit/b7b376d}{\texttt{shiftTooManyBits}} & ignores integer promotion & \xmark \\
\rowcolor{rowalt}
\href{https://github.com/cppcheck-opensource/cppcheck/commit/b7b376d}{\texttt{shiftTooManyBitsSigned}} & ignores integer promotion & \cmark \\
\midrule
\multicolumn{3}{@{}l}{\textit{Semgrep}} \\
\rowcolor{rowalt}
\href{https://github.com/semgrep/semgrep-rules/commit/c4611ad}{\texttt{tainted-url-host}} & SSRF rule mixes in redirects & \cmark \\
\href{https://github.com/semgrep/semgrep-rules/commit/6f9c68d}{\texttt{third-party-action-not-pinned}\ldots} & allowlist misses \texttt{github/} & \xmark \\
\midrule
\multicolumn{3}{@{}l@{}}{Controls flagged: CodeQL 0/9, Infer 0/4 (no I--M fix), Cppcheck 0/9, Semgrep 2/9.} \\
\bottomrule
\end{tabularx}}
\end{table}

\noindent\textbf{Validating the I--M Edge Against Upstream Rule Fixes.} We use CodeQL's own rule-fix history as an independent oracle: 5 Java queries the maintainers later patched for rule-design defects. From the ``before'' side of each fixing pull request we reconstruct the pre-fix mechanism (\Cref{tab:im-validation}) and run the code-independent I--M check. It flags all 5 with the correct diagnosis and raises no false flag on 9 well-designed rules.

To test whether the I--M check generalizes beyond CodeQL, we build the same oracle for three more tools (\Cref{tab:im-validation}).
For each tool, we label the rule changes in its commit log and release notes, take security rules that no false-positive fix touched as negative controls, and run the check on the pre-fix version of each rule five times, taking the majority vote.
Outside CodeQL, only 5 of the 558 labeled rule changes repair an I--M defect.
The check flags 3 of these 5 defects, two of the three in Cppcheck's shift checker, and 2 of the 22 controls.
It also reports a further Cppcheck defect that the maintainers independently fixed in November 2026 (\href{https://github.com/cppcheck-opensource/cppcheck/pull/8899}{PR \#8899}).

\label{sec:tool-calling}The tool-call budget of $k{=}50$ is never reached: on OWASP and Java, a warning needs at most 39 and 42 tool calls, respectively (14.8 on average for Java). The 17 misclassifications use a comparable number of calls to the 1{,}929 correct decisions (median $6$ vs.\ $4$; Mann--Whitney $p{=}0.107$)~\cite{mann1947test}, suggesting that these errors are not caused by the agent stopping early.

\finding{3}{Each edge contributes distinctly. M--O and I--O decide whether a warning is kept, and they are complementary: removing I--O or M--O lowers F1 by 4.75 and 2.66 percentage points. The I--M edge adds a separate, rule-level output that flags the underlying rule defect.}

\subsection{RQ4: Generalizability Analysis}\label{sec:rq4}

To evaluate whether \ourtool{} generalizes beyond Java and CodeQL, we apply it to two C/C++ analyzers, Infer~\cite{fbinfer} and Cppcheck~\cite{cppcheck}, on 11 OSS C/C++ projects (\Cref{tab:rq4-cpp}). This simultaneously tests four orthogonal generalization axes: \textit{cross-language} (Java to C/C++), \textit{cross-tool} (CodeQL to Infer and Cppcheck), \textit{cross-paradigm} (taint tracking to abstract interpretation), and \textit{cross-domain} (web-injection flaws to systems memory-safety bugs).

As \Cref{tab:rq4-cpp} shows, \ourtool{} retains 92 of the 1{,}211 Infer warnings, of which 55 are real defects and 37 are false positives, a precision of 59.8\%.
It wrongly filters out 3 of the 6 security-relevant defects, one in \texttt{ntopng} and two in \texttt{tpm2-tss}.
Most of the 37 residual false positives are outside \ourtool{}'s scope: they depend on a project-level contract that is not visible in the code around the warning (\S\ref{sec:error-analysis}). 
Among the retained findings, \ourtool{} surfaced a heap out-of-bounds read in \texttt{tpm2-tss} (CVE-2026-73980, \Cref{lst:tpm2}) that had been buried among 357 low-confidence Infer warnings: \texttt{check\_out\_string} reads the event data with \texttt{strncmp} before checking its size. The maintainers have fixed it and disclosed it publicly.

\begin{lstlisting}[language=C,caption={Heap out-of-bounds read found by \ourtool{} in \texttt{tpm2-tss} (CVE-2026-73980).},label=lst:tpm2,float]
// (*@\href{https://github.com/tpm2-software/tpm2-tss/blob/4.1.3/src/tss2-fapi/ifapi_eventlog_system.c\#L586}{tpm2-tss/.../ifapi\_eventlog\_system.c\#L586}@*)
static TSS2_RC check_out_string(
    const IFAPI_FIRMWARE_EVENT *in,
    const char *string) {
  if (strncmp((const char *)&in->data.buffer[0],
      string, strlen(string)) != 0) (*@\hfill\colorbox{shallowred}{\scriptsize\textsf{$\leftarrow$ over-read}}@*)
    return_error2(/* ... */);
  if (in->data.size == strlen(string)) // too late
    /* ... */
}
// caller (L670)
r = check_out_string(out,
    "BOOT ATTEMPTS OMITTED"); (*@\hfill\colorbox{shallowred}{\scriptsize\textsf{$\leftarrow$ flagged}}@*)
\end{lstlisting}

\noindent\textbf{Robustness to Short Rule Documentation.}
The median rule documentation has 159 words for CodeQL, 54.5 for Infer, and 11 for Cppcheck, which documents each checker only by the message template that it prints.
To test whether \ourtool{} depends on rich documentation, we run it on Cppcheck's error and warning checkers over all 11 C/C++ projects.
As \Cref{tab:rq4-cpp} shows, \ourtool{} reduces the 259 warnings to 50, and precision rises from 7.3\% (19/259) to 38.0\% (19/50), a Precision Lift $\Delta P$ of 418\% at a Recall Cost $\Delta R$ of 0\%.
\ourtool{} removes 209 of the 240 false positives and keeps all 19 real defects, including the only security-relevant one.

\begin{table}[t]
\caption{Per-project results on the 11 C/C++ projects (\ourtool{} over Infer and Cppcheck). 
\emph{Vulns}: real vulnerabilities found (\Cref{tab:findings-summary}).}
\label{tab:rq4-cpp}
\centering
\setlength{\tabcolsep}{3pt}
\renewcommand{\arraystretch}{0.9}
\resizebox{\linewidth}{!}{%
\begin{tabular}{@{}lrr rrrrr rrrrr r@{}}
\toprule
& & & \multicolumn{5}{c}{\textbf{Infer}} & \multicolumn{5}{c}{\textbf{Cppcheck}} & \\
\cmidrule(lr){4-8}\cmidrule(lr){9-13}
Project & Stars & LoC & \# Warn. & Retained & TP & FP & FN & \# Warn. & Retained & TP & FP & FN & Vulns \\
\midrule
\rowcolor{rowalt}
\href{https://github.com/liblouis/liblouis}{\texttt{liblouis}} & 354 & 19.5k & 99 & 15 & 15 & 0 & 0 & 12 & 0 & 0 & 0 & 0 & 0 \\
\href{https://github.com/Exiv2/exiv2}{\texttt{exiv2}} & 1.2k & 64.0k & 99 & 0 & 0 & 0 & 0 & 4 & 0 & 0 & 0 & 0 & 0 \\
\rowcolor{rowalt}
\href{https://github.com/tpm2-software/tpm2-tss}{\texttt{tpm2-tss}} & 916 & 149.8k & 357 & 1 & 1 & 0 & 2 & 3 & 1 & 1 & 0 & 0 & 1 \\
\href{https://github.com/redis/redis}{\texttt{redis}} & 77.5k & 150.5k & 129 & 21 & 2 & 19 & 0 & 4 & 2 & 1 & 1 & 0 & 1 \\
\rowcolor{rowalt}
\href{https://github.com/fmtlib/fmt}{\texttt{fmt}} & 25.9k & 23.7k & 1 & 1 & 0 & 1 & 0 & 22 & 0 & 0 & 0 & 0 & 0 \\
\href{https://github.com/ntop/ntopng}{\texttt{ntopng}} & 8.4k & 101.6k & 58 & 19 & 16 & 3 & 1 & 50 & 19 & 6 & 13 & 0 & 1 \\
\rowcolor{rowalt}
\href{https://github.com/Kitware/CMake}{\texttt{cmake}} & 8.2k & 335.2k & 135 & 9 & 1 & 8 & 0 & 56 & 6 & 1 & 5 & 0 & 0 \\
\href{https://github.com/hunspell/hunspell}{\texttt{hunspell}} & 2.6k & 18.6k & 6 & 3 & 3 & 0 & 0 & 8 & 0 & 0 & 0 & 0 & 0 \\
\rowcolor{rowalt}
\href{https://github.com/vstakhov/libucl}{\texttt{libucl}} & 1.7k & 14.9k & 9 & 3 & 2 & 1 & 0 & 7 & 2 & 0 & 2 & 0 & 0 \\
\href{https://github.com/libimobiledevice/libplist}{\texttt{libplist}} & 644 & 11.4k & 12 & 8 & 8 & 0 & 0 & 1 & 0 & 0 & 0 & 0 & 0 \\
\rowcolor{rowalt}
\href{https://github.com/cfengine/core}{\texttt{cfengine}} & 540 & 170.4k & 306 & 12 & 7 & 5 & 0 & 92 & 20 & 10 & 10 & 0 & 1 \\
\midrule
\textbf{Total} &-- &-- & \textbf{1,211} & \textbf{92} & \textbf{55} & \textbf{37} & \textbf{3} & \textbf{259} & \textbf{50} & \textbf{19} & \textbf{31} & \textbf{0} & \textbf{4} \\
\bottomrule
\end{tabular}%
}
\end{table}

\smallskip
\finding{4}{\ourtool{} generalizes to C/C++, two new tools (Infer and Cppcheck), and a new analysis paradigm (abstract interpretation). On 11 C/C++ projects, it reduces 1{,}211 Infer warnings to 92 and 259 Cppcheck warnings to 50, even with single-sentence rule documentation.}
\subsection{RQ5: Practicality Analysis}\label{sec:rq5}

Beyond benchmark evaluation, we deploy \ourtool{} on 10 Java real-world projects to assess its practicality along two dimensions: \ding{182}~confirming real vulnerabilities in production code, and \ding{183}~surfacing rule defects in the tool's rule implementations that the Semantic Consistency Triangle can diagnose.

\noindent\textbf{Warning Filtering Effectiveness:}
{Across the 10 Java projects, CodeQL produced 646 warnings. \ourtool{} removed 265 of them (a 41\% reduction), retaining 381. The source audit (\S\ref{sec:setup}) finds 342 real defects (49 security bugs and 293 lower-severity code-quality defects, predominantly CWE-117 log-forging), leaving 39 residual false positives, a retained-set precision of 89.8\%, up from 53.9\% ($\Delta P = 66.6\%$). \ourtool{} also identifies the cause of most remaining false positives: 28 of 39 come from one over-approximating rule, \texttt{apache/dubbo}'s \texttt{sensitive-log} (which flags thin parameter-forwarding wrappers), that \ourtool{}'s rule-level check flagged as defective and reported upstream, now merged (\Cref{tab:findings-summary}).
A recall audit of the filtered set found \ourtool{} over-filtered 6 real defects for a recall of 98.3\%, a Recall Cost $\Delta R$ of 1.7\% (\Cref{tab:rq5-perproject}): an unauthenticated SSRF, three path-traversal sinks whose guards it incorrectly judged sufficient, and two low-severity non-HTTPS Maven-URL warnings. All ten upstream-reported vulnerabilities were retained. On real code, the I--O check filtered 57 false positives on which M--O found no mechanism failure (\eg{} the Dubbo QoS case, \S\ref{sec:motivating}).}

Per warning, \ourtool{} uses on average 14.8 tool calls, 149\,s, and \$0.020 on the Java projects, and 11.1 to 12.1 tool calls, 185 to 198\,s, and about \$0.03 on the C/C++ projects.
At a conservative five minutes per warning~\cite{codecureagent}, this cuts manual triage on the 10 Java projects from 53.8 to 31.8 hours.

\begin{table}[t]
\caption{Results on the 10 Java projects (\ourtool{} over CodeQL).  \emph{Vulns}: reported upstream (\Cref{tab:findings-summary}).}
\label{tab:rq5-perproject}
\centering
\resizebox{\linewidth}{!}{%
\begin{tabular}{@{}lrrrrrrr@{}}
\toprule
Project & Stars & \# Warnings & Retained & TP & FP & FN & Vulns \\
\midrule
\rowcolor{rowalt}
\href{https://github.com/jeecgboot/JeecgBoot}{\texttt{jeecgboot/JeecgBoot}}    & 46.9k & 293 & 221 & 214 & 7 & 1 & 2 \\
\href{https://github.com/google/guava}{\texttt{google/guava}}          & 51.5k & 95  & 4   & 4   & 0 & 0 & 0 \\
\rowcolor{rowalt}
\href{https://github.com/apache/incubator-seata}{\texttt{apache/seata}}          & 26.0k & 67  & 37  & 37  & 0 & 0 & 1 \\
\href{https://github.com/apache/dubbo}{\texttt{apache/dubbo}}          & 41.5k & 61  & 39  & 11  & 28 & 0 & 4 \\
\rowcolor{rowalt}
\href{https://github.com/PerfreeBlog/PerfreeBlog}{\texttt{PerfreeBlog/PerfreeBlog}}   & 105 & 46  & 35  & 34  & 1 & 3 & 1 \\
\href{https://github.com/apache/pdfbox}{\texttt{apache/pdfbox}}         & 3.1k & 40  & 15  & 14  & 1 & 0 & 1 \\
\rowcolor{rowalt}
\href{https://github.com/opensagres/xdocreport}{\texttt{opensagres/xdocreport}} & 1.3k & 36  & 26  & 24  & 2 & 2 & 1 \\
\href{https://github.com/apache/commons-io}{\texttt{apache/commons-io}}     & 1.1k & 6   & 4   & 4   & 0 & 0 & 0 \\
\rowcolor{rowalt}
\href{https://github.com/apache/commons-lang}{\texttt{apache/commons-lang}}   & 3.0k & 1   & 0   & 0   & 0 & 0 & 0 \\
\href{https://github.com/FasterXML/jackson-core}{\texttt{FasterXML/jackson-core}}& 2.4k & 1   & 0   & 0   & 0 & 0 & 0 \\
\midrule
\textbf{Total (10 projects)} & & \textbf{646} & \textbf{381} & \textbf{342} & \textbf{39} & \textbf{6} & \textbf{10} \\
\bottomrule
\end{tabular}
}
\end{table}

\begin{table}[]
\caption{\ourtool{}'s real-world findings.}
\label{tab:findings-summary}
\centering
\footnotesize
\setlength{\tabcolsep}{3pt}
\renewcommand{\arraystretch}{0.9}
\resizebox{0.84\linewidth}{!}{%
\begin{tabular}{@{}l >{\raggedright\arraybackslash}p{6.35cm} r@{}}
\toprule
 & \textbf{Finding} & \textbf{Status} \\
\midrule
\multicolumn{3}{@{}l}{\textit{\textbf{I--M Rule Defects}}} \\
\midrule
\rowcolor{rowalt}
CodeQL & Strong EC flagged weak (\href{https://github.com/github/codeql/pull/21594}{\#21594}) & merged \\
CodeQL & Format-specifier misparse (\href{https://github.com/github/codeql/pull/21493}{\#21493}) & merged \\
\rowcolor{rowalt}
Cppcheck & \texttt{containerOutOfBounds} wrong CWE (\href{https://trac.cppcheck.net/ticket/15223}{\#15223}) & pending \\
Semgrep & \texttt{insecure-use-strtok-fn} over-match (\href{https://github.com/semgrep/semgrep-rules/issues/3772}{\#3772}) & pending \\
\midrule
\multicolumn{3}{@{}l}{\textit{\textbf{M--O Rule Defects}}} \\
\midrule
\rowcolor{rowalt}
CodeQL & Over-broad taint flow (\href{https://github.com/github/codeql/issues/21066}{\#21066}) & merged \\
  & Bounds-check in taint sink (\href{https://github.com/github/codeql/pull/21608}{\#21608}) & merged \\
\rowcolor{rowalt}
  & Sink-kind over-merge (\href{https://github.com/github/codeql/pull/21741}{\#21741}) & merged \\
  & Over-broad log-name regex (\href{https://github.com/github/codeql/pull/21650}{\#21650}) & merged \\
\rowcolor{rowalt}
  & Path sanitizer missed (\href{https://github.com/github/codeql/pull/21652}{\#21652}) & merged \\
  & Missing log sanitizers (\href{https://github.com/github/codeql/pull/21654}{\#21654}) & merged \\
\rowcolor{rowalt}
  & Missing regex validators (\href{https://github.com/github/codeql/pull/21656}{\#21656}) & merged \\
Semgrep & Double-free / use-after-free over-flag (\href{https://github.com/semgrep/semgrep-rules/issues/3770}{\#3770}) & pending \\
\rowcolor{rowalt}
Infer & \texttt{DataBuf::data()} modeled nullable & pending \\
\midrule
\multicolumn{3}{@{}l}{\textit{\textbf{Reported Vulnerabilities}}} \\
\midrule
\rowcolor{rowalt}
Java & \href{https://github.com/PerfreeBlog/PerfreeBlog}{\texttt{PerfreeBlog}} (\href{https://github.com/PerfreeBlog/PerfreeBlog/commit/103c79165e3a41a1729188fdc8a1e90c97c0a06d}{CVE-2025-60319}) & fixed \\
  & \href{https://github.com/apache/pdfbox}{\texttt{pdfbox}} (\href{https://issues.apache.org/jira/browse/PDFBOX-6180}{CVE-2026-33929}) & fixed \\
\rowcolor{rowalt}
  & \href{https://github.com/jeecgboot/JeecgBoot}{\texttt{JeecgBoot}} (\href{https://github.com/jeecgboot/JeecgBoot/pull/9476}{CWE-20}) & fixed \\
  & \href{https://github.com/jeecgboot/JeecgBoot}{\texttt{JeecgBoot}} (\href{https://github.com/jeecgboot/JeecgBoot/pull/9476}{CWE-862}) & fixed \\
\rowcolor{rowalt}
  & \href{https://github.com/apache/incubator-seata}{\texttt{seata}} (CWE-502) & pending \\
  & \href{https://github.com/apache/dubbo}{\texttt{dubbo}} (CWE-294) & pending \\
\rowcolor{rowalt}
  & \href{https://github.com/apache/dubbo}{\texttt{dubbo}} (CWE-400, $\times$2) & won't fix \\
  & \href{https://github.com/apache/dubbo}{\texttt{dubbo}} (CWE-502) & pending \\
\rowcolor{rowalt}
  & \href{https://github.com/opensagres/xdocreport}{\texttt{xdocreport}} (\href{https://github.com/opensagres/xdocreport/pull/735}{CVE-2025-65482 bypass}) & fixed \\
\midrule
\rowcolor{rowalt}
C/C++ & \href{https://github.com/tpm2-software/tpm2-tss}{\texttt{tpm2-tss}} (\href{https://github.com/tpm2-software/tpm2-tss/security/advisories/GHSA-q759-vqg7-8rc5}{CVE-2026-73980}) & fixed \\
  & \href{https://github.com/redis/redis}{\texttt{redis}} (\href{https://github.com/redis/redis/issues/16269}{CWE-457}) & pending \\
\rowcolor{rowalt}
  & \href{https://github.com/ntop/ntopng}{\texttt{ntopng}} (\href{https://github.com/ntop/ntopng/issues/11270}{CWE-457}) & fixed \\
  & \href{https://github.com/cfengine/core}{\texttt{cfengine}} (\href{https://github.com/cfengine/core/commit/17d6795198}{CWE-121}) & fixed$^\dagger$ \\
\bottomrule
\multicolumn{3}{@{}l}{\footnotesize $^\dagger$ Found independently and fixed upstream by others.} \\
\end{tabular}}
\end{table}

\noindent\textbf{Reported Vulnerabilities.}
{As shown in \Cref{tab:findings-summary}, \ourtool{} reported 13 real-world vulnerabilities, 10 in Java and three in C/C++. The C/C++ ones are a heap out-of-bounds read in \texttt{tpm2-tss} (CVE-2026-73980), and an uninitialized read in \texttt{ntopng}, both fixed by the maintainers, and an uninitialized read in \texttt{redis}, which is pending (\S\ref{sec:rq4}). A fourth C/C++ finding, a stack buffer overflow in \texttt{cfengine}, had already been fixed upstream by others.
Of the 10 Java findings, 7 are acknowledged by maintainers: 5 patched (including CVE-2025-60319 and CVE-2026-33929) and 2 won't fix; 3 remain pending under responsible disclosure. With the fixed \texttt{tpm2-tss} and \texttt{ntopng} reads, 9 of the 13 vulnerabilities are acknowledged.}
We detail one case, the Apache PDFBox path-traversal bypass (CVE-2026-33929). As shown in \Cref{lst:pdfbox-bypass}, the official patch for CVE-2026-23907 validates extracted file paths using \texttt{startsWith()}, but omits a trailing separator in the reference path. This allows an attacker to bypass the check via sibling directory prefixes: a malicious entry targeting \texttt{/home/Jonathan} would pass the validation intended to restrict writes to \texttt{/home/Jon}.

\begin{figure}[t]
\centering
\subfloat[Over-broad taint flow (issue \#21066)]{\includegraphics[width=0.82\linewidth]{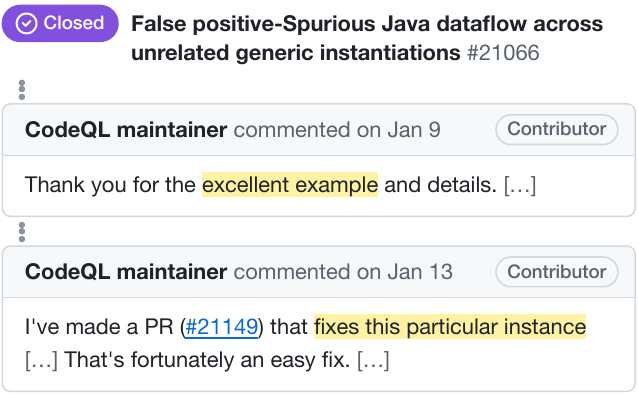}\label{fig:gh-21066}}\\
\subfloat[Missing log sanitizers (PR \#21654)]{\includegraphics[width=0.82\linewidth]{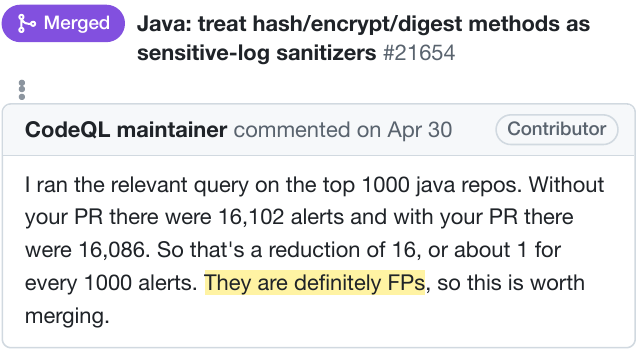}\label{fig:gh-21654}}
\caption{CodeQL maintainers' replies to our rule-defect reports.}
\label{fig:dev-feedback}
\end{figure}

\noindent\textbf{SAST Rule Defects.}
Besides the per-warning decision, \ourtool{} reports rule defects, which form the rule-level report $\mathcal{G}$ (\S\ref{sec:problem-def}). As shown in \Cref{tab:findings-summary}, \ourtool{} found 8 rule defects in CodeQL on the 10 Java projects. The maintainers merged fixes for all 8. A CodeQL maintainer called our report of over-broad taint flow across unrelated generic instantiations an ``excellent example'' (\href{https://github.com/github/codeql/issues/21066\#issuecomment-3728895364}{\#21066}; \Cref{fig:gh-21066}), and a fix was merged. For our fix to \texttt{java/sensitive-log}, the maintainer ran the query on the top 1{,}000 Java repositories and judged the removed warnings ``definitely FPs\ldots{} worth merging'' (\href{https://github.com/github/codeql/pull/21654\#issuecomment-4352386781}{\#21654}; \Cref{fig:gh-21654}).
Across our C/C++ analyses, \ourtool{} identified five additional rule defects across four tools (3 I--M and 2 M--O). All were reported upstream: the CodeQL format-specifier fix is merged, Cppcheck maintainers opened a ticket for the \texttt{containerOutOfBounds} CWE mismatch, and the other three are pending.

\begin{lstlisting}[language=Java,caption={Path traversal bypass discovered by \ourtool{} in Apache PDFBox (CVE-2026-33929).},label=lst:pdfbox-bypass,float]
private static void extractFile(String directoryPath,
    String filename, /* ... */) throws IOException {
    File file = new File(directoryPath, filename);
    File parentDir = file.getParentFile();
    // VULNERABLE: directoryPath lacks trailing separator
    if (!parentDir.getCanonicalPath()
            .startsWith(directoryPath)) {  // bypass!
        System.err.println("Ignoring " + filename);
        return;
    }
    // ... write file ...
}
\end{lstlisting}

\finding{5}{\ourtool{} surfaces 13 rule defects across four SAST tools (9 merged upstream), and reports 13 vulnerabilities (9 acknowledged by maintainers, including 3 CVEs), showing practicality for both warning confirmation and upstream SAST rule improvement.}

\section{Discussion}\label{sec:discussion}

\subsection{Limitations}

\ourtool{} builds the mechanism $M_{r_i}$ from rule documentation and implementation, enabling faithful, explainable modeling but tying accuracy to rule transparency. Documentation and the deployed query can diverge; we do not yet quantify this gap, and an unfaithful $M_{r_i}$ weakens every M--O and I--M check. Future work will audit extracted $M_{r_i}$ against query implementations and approximate hidden semantics via historical-warning mining and black-box behavioral inference.

\subsection{Error Analysis}\label{sec:error-analysis}
The 17 missed vulnerabilities (\Cref{tab:result}) fall into three patterns: \ding{182}~12 path-traversal cases in which the agent misreads \texttt{java.io.File()} absolute-path semantics, assuming a constant \texttt{child} mitigates attacker-controlled \texttt{parent}; \ding{183}~3 context-inappropriate sanitization cases, where HTML-escaping (\texttt{HtmlUtils.htmlEscape}) is wrongly accepted as sufficient for session storage; and \ding{184}~2 unresolved cases involving factory indirection or deployment context. Richer API and deployment-context modeling would address them.

The residual false positives on C/C++ (\S\ref{sec:rq4}) mostly stem from two project-level contracts: of the 37 on Infer (\Cref{tab:rq4-cpp}), 11 are uninitialized-value warnings in the \texttt{redis} parsers for replies that Redis itself generates, and 10 are null dereferences of pointers returned by the allocators \texttt{zmalloc} and \texttt{xmalloc}, which abort instead of returning null.

\subsection{Threats to Validity}

\noindent\textbf{Internal Validity.}
\ding{182} To mitigate \textit{LLM non-determinism}, we average each measurement over three runs, observing negligible run-to-run variation.
\ding{183} To mitigate \textit{incomplete evidence} from a bounded investigation (a $k{=}50$ tool-call budget), we adopt a conservative default (\S\ref{sec:triangle-checking}) that retains warnings the budget leaves unresolved, trading precision for recall; our tool-call analysis (\S\ref{sec:ablation}) further shows misclassifications do not concentrate at low call counts.

\noindent\textbf{External Validity.}
\ding{182} The OWASP Benchmark may suffer from \textit{data leakage}; to mitigate it, we also evaluate on real-world code, where the new findings of \S\ref{sec:rq5} were absent from any public database at disclosure.
\ding{183} To mitigate \textit{limited generalizability}, we evaluate three SAST tools (CodeQL, Infer, Cppcheck) and two analysis paradigms (taint tracking, abstract interpretation). We additionally {evaluate three other LLMs, which perform comparably (F1 from 98.77\% to 99.89\%; see~\cite{triguard-repo} for details).}
\ding{184} To mitigate the \textit{limited coverage of a single benchmark}, whose false positives are all M--O, we test the I--O edge on the real-world projects and the I--M edge against the rule fixes of four tools.

\section{Conclusion}
In this paper, we presented the Semantic Consistency Triangle, which decomposes SAST warning confirmation into three consistency edges across two scopes, and \ourtool{}, its agentic instantiation that needs only a tool's rule documentation and the project source code. \ourtool{} filters individual false positives and surfaces the rule defects behind systematic ones for upstream repair. 
On the OWASP Benchmark, \ourtool{} raises CodeQL's precision from 72.71\% to 100\% at 98.80\% recall, generalizes to C/C++ with Infer and Cppcheck, and reports 13 vulnerabilities and 13 rule defects across four SAST tools (9 merged upstream).

\section*{Acknowledgment}
We thank the anonymous reviewers for their constructive comments. We also thank the maintainers of the SAST tools and open-source projects in our study for investigating the issues we reported. We are especially grateful to those who reviewed and merged our patches. This work was supported by Google Cloud credits from the Gemini Academic Program.

\bibliographystyle{IEEEtran}
\bibliography{references}

\end{document}